\documentclass[aps,prl,reprint,superscriptaddress,longbibliography,raggedbottom]{revtex4-2}
\usepackage{amsmath,amssymb,bm}
\newcommand{\Ra}{\mathrm{Ra}}
\newcommand{\Pran}{\mathrm{Pr}}
\newcommand{\Nu}{\mathrm{Nu}}
\newcommand{\bu}{\bm{u}}
\newcommand{\xiH}{\bm{\xi}_h}
\newcommand{\avg}[1]{\left\langle #1\right\rangle}
\newcommand{\dd}{\,\mathrm{d}}
\newcommand{\nrm}[2]{\left\|#1\right\|_{#2}}
\begin{document}
\title{Rigorous $\Ra^{2/5}$ bound on heat transport in stress-free Rayleigh--B\'enard convection}
\author{Zijing Ding}
\affiliation{International Research Center for Intelligent Fluid Mechanics, Harbin Institute of Technology, 150001, China.}
\author{Xiaowei Jin}
\affiliation{International Research Center for Intelligent Fluid Mechanics, Harbin Institute of Technology, 150001, China.}
\author{Hui Li}
\affiliation{International Research Center for Intelligent Fluid Mechanics, Harbin Institute of Technology, 150001, China.}
\author{Baole Wen}
\email[]{bwen@nyit.edu}
\affiliation{Department of Mathematics, New York Institute of Technology, Old Westbury, NY 11568, USA.}

\begin{abstract}
The best previously established rigorous upper bounds on heat transport in stress-free Rayleigh--B\'enard convection scale as $\Ra^{5/12}$ at large Rayleigh number, in two dimensions uniformly in the Prandtl number and in three dimensions at infinite Prandtl number. We improve the exponent to $2/5$ in both settings by exploiting a fourth-moment vorticity constraint. The associated quartic dissipation controls a vertically weighted enstrophy, which bounds the near-wall vertical velocity through a weighted elliptic estimate. The resulting bound on the Nusselt number is $\Nu\leq C_n\Ra^{2/5}$ as $\Ra\rightarrow\infty$, where $C_2=(45/2048)^{1/10}$ and $C_3=(15/512)^{1/10}$ in two and three dimensions, respectively. It holds for the limit superior of time-averaged heat transport along any finite-energy trajectory and is uniform in the horizontal periods and, in two dimensions, in the Prandtl number. These results demonstrate that higher-order vorticity constraints can yield stronger asymptotic bounds on turbulent heat transport than those obtained using conventional quadratic balances.

%The strongest previously established rigorous upper bounds on heat transport in stress-free Rayleigh--B\'{e}nard convection scale as $\Ra^{5/12}$ in the large-Rayleigh-number limit, both in two dimensions uniformly in the Prandtl number and in three dimensions at infinite Prandtl number. We improve the exponent to $2/5$ in both settings by exploiting a fourth-moment vorticity constraint. The quartic dissipation in the fourth-moment vorticity balance controls a vertically weighted enstrophy, which in turn bounds the horizontal $L^2$ norm of the vertical velocity near the plates through a weighted elliptic estimate based on Fourier decomposition and Green's functions. At infinite Prandtl number, the elliptic nature of the vorticity equation permits a vector generalization of this constraint in three dimensions. The resulting bound on the Nusselt number is $\Nu\leq\max\{1,C_n\Ra^{2/5}\}$, where $C_2=(45/2048)^{1/10}$ and $C_3=(15/512)^{1/10}$ in two and three dimensions, respectively. The bounds hold for the limit superior of time-averaged heat transport along any finite-energy trajectory and are uniform in the horizontal periods and, in two dimensions, in the Prandtl number. These results demonstrate that higher-order vorticity constraints can yield stronger asymptotic bounds on turbulent heat transport than those obtained using conventional quadratic balances.
\end{abstract}
\maketitle

How rapidly can a buoyancy-driven flow transport heat as the thermal forcing increases? Rayleigh--B\'{e}nard convection provides a canonical setting for this question~\cite{Ahlers2009,Chilla2012,Xia2025}. Its dimensionless global heat flux, measured by the Nusselt number $\Nu$, depends on the Rayleigh number $\Ra$, the Prandtl number $\Pran$, the domain geometry, and the mechanical boundary conditions. Rigorous upper bounds constrain possible asymptotic transport laws without assuming a particular flow morphology or statistical state~\cite{Busse1969,Howard1972,Doering1996,Plasting2003,Otto2011}. Earlier numerical and asymptotic investigations of variational bounds identified the $5/12$ exponent for stress-free convection in two dimensions~\cite{Otero2002} and at infinite $\Pran$~\cite{Plasting2005,Ierley2006}. Subsequently, for impermeable stress-free plates, Whitehead and Doering established $\Nu\leq0.2891\Ra^{5/12}$ at large $\Ra$ in two dimensions uniformly in $\Pran$~\cite{Whitehead2011}, and $\Nu\leq0.28764\Ra^{5/12}$ in three dimensions at infinite $\Pran$~\cite{Whitehead2012}. These results were derived using the background-field method, exploiting the quadratic enstrophy balance in addition to the usual energy balances. Further developments include numerical optimization and extensions of the background-field method~\cite{Wen2015PRE,DingKerswell20,Fantuzzi2022}, as well as subsequent analyses of convection with stress-free and Navier-slip boundaries~\cite{Drivas2022,Bleitner2024,Seis2026}. In particular, the direct bounding approach recovers the $5/12$ exponent using quadratic energy and enstrophy constraints~\cite{Bleitner2024}. Despite these advances, the best rigorous upper-bound exponent for stress-free convection in these settings has remained unchanged.

In contrast, direct numerical simulations of two-dimensional convection between stress-free plates at finite $\Pran$ suggest heat-transport exponents approaching $1/3$~\cite{Wang2020}. The classical $\Nu\sim\Ra^{1/3}$ scaling is also predicted by asymptotic analyses and supported by numerical computations of steady roll solutions with fixed horizontal periods at both finite~\cite{ChiniCox2009,Wen2020JFM} and infinite~\cite{Jimenez1987,Vynnycky2013} $\Pran$. These findings, however, do not rule out the existence of other solutions of the governing equations, either steady or time-dependent, that achieve asymptotic heat-transport exponents greater than $1/3$. Whether such solutions exist remains a fundamental open question. Rigorous upper bounds constrain the possible heat-transport scalings of all admissible solutions, independently of their flow morphology or dynamical stability.

Here, we extend the direct bounding approach of \citet{Otto2011} and \citet{Bleitner2024} by exploiting the fourth-moment vorticity balance in addition to the conventional quadratic energy and enstrophy balances. This additional constraint enables us to improve the upper-bound exponent from $5/12$ to $2/5$ in two dimensions uniformly in $\Pran$ and in three dimensions at infinite $\Pran$. Although the normal derivative of the vertical velocity need not vanish at stress-free plates, the horizontal vorticity does vanish, providing a boundary constraint that is central to our approach. The associated quartic dissipation controls the wall-normal variation of the squared vorticity magnitude and thereby bounds a vertically weighted enstrophy. A weighted elliptic estimate then translates this control into a bound on the horizontal $L^2$ norm of the near-wall vertical velocity. The same mechanism extends to three dimensions at infinite $\Pran$, where the vertical vorticity vanishes and the horizontal vorticity satisfies an elliptic vector equation.

\textit{Equations and main result.---}Consider a horizontally periodic layer $\Omega=\mathbb T^{n-1}\times(0,1)$ in spatial dimension $n=2$ or $3$, where $\mathbb T^{n-1}$ denotes the horizontal torus with arbitrary periods. In thermal-diffusion units, the Boussinesq equations read
\begin{align}
 \Pran^{-1}(\partial_t\bu+\bu\cdot\nabla\bu)
 &=-\nabla p+\Delta\bu+\Ra T\bm e_z,\nonumber\\
 \partial_t T+\bu\cdot\nabla T&=\Delta T,\quad
 \nabla\cdot\bu=0.\label{eq:model}
\end{align}
Here, $\bu=(\bm u_h,w)$ and $T$ denote velocity and temperature, with $\bm u_h$ and $w$ being the horizontal and vertical velocity components, respectively.
Setting $\Pran^{-1}=0$ gives the infinite-$\Pran$ system. The impermeable, stress-free, and fixed-temperature boundary conditions are
\begin{equation}
 w=\partial_z\bm u_h=0,\quad T|_{z=0}=1,\quad T|_{z=1}=0.
\end{equation}
Throughout, overbars and angle brackets denote normalized horizontal and volume averages, respectively, and $\nrm{X}{b}=\avg{|X|^b}^{1/b}$ for $1\leq b<\infty$.
The time average over $I=[s,s+\ell]$ is denoted by $[X]_I=\ell^{-1}\int_s^{s+\ell}X(t)\dd t$.
We define the Nusselt number as
\begin{equation}
 \Nu=1+\limsup_{t\to\infty}\frac1t\int_0^t\avg{wT}\dd\tau,
\end{equation}
without assuming the existence of a long-time average. Our main result is that, for $\Ra\rightarrow\infty$,
\begin{equation}
 \Nu\leq C_n\Ra^{2/5},\;
 C_n=\left(\frac{15(n+1)}{2048}\right)^{\frac{1}{10}},
 \label{eq:result}
\end{equation}
in two dimensions for $0<\Pran\leq\infty$ and in three dimensions for $\Pran=\infty$, uniformly in the horizontal periods and, in two dimensions, in $\Pran$.
The initial temperature satisfies $T_0-(1-z)\in L^2$, without a pointwise restriction. At finite $\Pran$, the initial velocity is a divergence-free $L^2$ field with zero normal trace; at infinite $\Pran$, the velocity is determined instantaneously by the Stokes equations, with the normalization $\avg{\bm u_h}=0$ ensuring uniqueness. 

\textit{Vorticity formulation and quadratic balances.---}We define the horizontal vorticity variable as $\xiH=\nabla_h w-\partial_z\bm u_h$.
In two dimensions, this reduces to the scalar vorticity $\omega=\partial_x w-\partial_z u$, while in three dimensions, $\xiH=(-\omega_y,\omega_x)$, where
$\bm{\omega}=\nabla\times\bu=(\omega_x,\omega_y,\omega_z)$. Thus, in three dimensions, $\xiH$ is the horizontal
vorticity vector rotated by $90^\circ$. The impermeable, stress-free boundary conditions imply $\xiH=0$ at both plates, providing a boundary constraint
that is central to our analysis. In both settings considered,
\begin{align}
 \Pran^{-1}(\partial_t\xiH+\bu\cdot\nabla\xiH)
 &=
 \Delta\xiH+\Ra\nabla_hT,\label{eq:vort}\\
 \Delta w&=\nabla_h\cdot\xiH.\label{eq:elliptic}
\end{align}
Equation~\eqref{eq:vort} follows from the absence of vortex
stretching in two dimensions and the absence of inertia
at infinite $\Pran$, while Eq.~\eqref{eq:elliptic} follows
from the definition of $\xiH$ and incompressibility.
The latter equation connects the vorticity field to the
vertical velocity responsible for convective heat transport.
In three dimensions at infinite $\Pran$, the vertical
vorticity satisfies $\Delta\omega_z=0$ with homogeneous
Neumann boundary conditions at the plates. Since its
horizontal mean vanishes by periodicity, $\omega_z=0$
throughout the domain.
By incompressibility, horizontal periodicity, and
impermeability at the flat plates,
$\avg{|\nabla\times\bu|^2}=\avg{|\nabla\bu|^2}$.
Consequently, in both settings considered here, enstrophy
and viscous dissipation coincide,
$e:=\avg{|\xiH|^2}=\avg{|\nabla\bu|^2}$,
and the kinetic energy balance is
\begin{equation}
 \frac{1}{2\Pran}\frac{\dd}{\dd t}\avg{|\bu|^2}
 +e=\Ra\avg{wT}.
 \label{eq:energy}
\end{equation}
This balance relates viscous dissipation to the energy
input by buoyancy, which is directly proportional to
the convective heat flux. At infinite $\Pran$, it reduces
to an instantaneous identity without the time derivative.

For each $\epsilon>0$, choose a sufficiently late regular
time $s$ such that $|\vartheta|\leq M=1/2+\epsilon$ for
$t\geq s$, where $\vartheta=T-1/2$.
Testing Eq.~\eqref{eq:vort} with $\xiH$, integrating by
parts, and applying the Cauchy--Schwarz, Young's, and
vertical Poincar\'e inequalities give
$\dd e/\dd t+\Pran\pi^2e\leq\Pran\Ra^2M^2$
at finite $\Pran$. At infinite $\Pran$,
$\nrm{\nabla\xiH}{2}^2\leq\Ra^2M^2$, using
$\nrm{\nabla_h\cdot\xiH}{2}\leq\nrm{\nabla\xiH}{2}$
by Parseval's identity.
Hence, the enstrophy remains bounded for sufficiently
large times in both settings. At finite $\Pran$, the
kinetic energy also remains bounded by the Poincar\'e
inequality and conservation of the mean horizontal
velocity. Since $\overline w=0$, we have
$|\avg{wT}|=|\avg{w\vartheta}|
\leq M\nrm{w}{2}\leq M\sqrt e/\pi$.
The convective heat flux is therefore bounded for
sufficiently large times and is locally integrable
in time by the finite-energy solution estimates,
ensuring that $\Nu$ is finite.
We may thus choose intervals $I_j=[s,s+\ell_j]$,
with $\ell_j\to\infty$, such that
$1+[\avg{wT}]_{I_j}\to\Nu$.
Averaging Eq.~\eqref{eq:energy} over these intervals
and taking $j\to\infty$, with the kinetic energy
endpoint term vanishing by boundedness at finite
$\Pran$ and being absent at infinite $\Pran$, yield
\begin{equation}
 E:=\lim_{j\to\infty}[e]_{I_j}
 =\Ra(\Nu-1).\label{eq:E}
\end{equation}
This exact relation between long-time-averaged
enstrophy and heat transport is one of the fundamental
constraints in our analysis.
All terms containing $\Pran^{-1}$ below are absent
at infinite $\Pran$.

\textit{Fourth-moment vorticity constraint.---}The key
additional constraint follows from the balance governing
the fourth moment of vorticity, $g=\avg{|\xiH|^4}$,
which gives greater weight to regions of large vorticity
magnitude than does the ordinary enstrophy.
At finite $\Pran$, the time derivative gives
$(1/4)\dd g/\dd t$, while the advective contribution
vanishes by incompressibility, horizontal periodicity,
and impermeability.

To evaluate the diffusion term in both dimensions,
we integrate by parts using horizontal periodicity
and $\xiH=0$ at both plates to obtain
\begin{equation}
 \avg{|\xiH|^2\xiH\cdot\Delta\xiH}
 =-\left\langle\sum_{j=1}^{n}
 \partial_j(|\xiH|^2\xiH)\cdot\partial_j\xiH
 \right\rangle,
\end{equation}
where $\partial_j$ denotes differentiation with respect
to the $j$th spatial coordinate. By the chain rule,
\begin{align}
 \partial_j(|\xiH|^2\xiH)
 &=|\xiH|^2\partial_j\xiH
 +2(\xiH\cdot\partial_j\xiH)\xiH=A\partial_j\xiH,
\end{align}
where $A=|\xiH|^2 I+2\xiH\xiH^{\mathsf T}$ is the
Jacobian matrix of $|\xiH|^2\xiH$ with respect to
$\xiH$, and $I$ is the $(n-1)$-dimensional identity
matrix.
Consequently, the diffusion term becomes
$\avg{|\xiH|^2\xiH\cdot\Delta\xiH}=-D_h-D_z$,
where the horizontal and vertical contributions to
the quartic dissipation are defined as
\begin{align}
 D_h&=\left\langle\sum_{j=1}^{n-1}
 (\partial_j\xiH)^{\mathsf T}A\partial_j\xiH
 \right\rangle, \quad
D_z&=\avg{(\partial_z\xiH)^{\mathsf T}A\partial_z\xiH}.
\end{align}
In the scalar case ($n=2$), we have
$D_h=3\avg{\omega^2|\partial_x\omega|^2}$ and
$D_z=3\avg{\omega^2|\partial_z\omega|^2}$.
Unlike in the quadratic enstrophy balance, the
diffusive dissipation is now weighted by the squared
vorticity magnitude.
Integrating the buoyancy forcing by parts in the
horizontal directions then yields the unified
fourth-moment balance
\begin{equation}
 \frac{1}{4\Pran}\frac{\dd g}{\dd t}+D_h+D_z
 =-\Ra\avg{\vartheta\nabla_h\cdot(|\xiH|^2\xiH)}.
 \label{eq:quartic}
\end{equation}
At infinite $\Pran$, this reduces to an instantaneous
identity without the time derivative.

To estimate the buoyancy forcing, we use the chain
rule to write
$\nabla_h\cdot(|\xiH|^2\xiH)
=\sum_{j=1}^{n-1}\bm e_j^{\mathsf T}A\partial_j\xiH$,
where $\bm e_j$ are the horizontal coordinate unit
vectors.
Since $A$ is symmetric positive semidefinite,
the Cauchy--Schwarz inequality and
$\operatorname{tr}A=(n+1)|\xiH|^2$ give
\begin{align}
 |\nabla_h\cdot(|\xiH|^2\xiH)|^2
 &\leq (n+1)|\xiH|^2\nonumber\\
 &\quad\times\sum_{j=1}^{n-1}
 (\partial_j\xiH)^{\mathsf T}A\partial_j\xiH.
\end{align}
Since $|\vartheta|\leq M$, applying the Cauchy--Schwarz
inequality to the volume average bounds the right-hand
side of Eq.~\eqref{eq:quartic} by
$\sqrt{n+1}\Ra M\sqrt{eD_h}$.
Completing the square in $\sqrt{D_h}$ then gives
\begin{equation}
 \frac{1}{4\Pran}\frac{\dd g}{\dd t}+D_z
 \leq\frac{n+1}{4}\Ra^2M^2e.
\end{equation}
Crucially, because the buoyancy forcing in the
vorticity equation involves only horizontal temperature
gradients, it can be estimated using only $e$ and $D_h$.
This allows us to eliminate $D_h$ while retaining
the entire vertical quartic dissipation $D_z$.

To quantify the wall-normal variation of the squared
vorticity magnitude, define
\begin{equation}
 f_z=\avg{(\xiH\cdot\partial_z\xiH)^2}
 =\tfrac14\nrm{\partial_z|\xiH|^2}{2}^2.
\end{equation}
Expanding the quadratic form in $D_z$ and applying
the Cauchy--Schwarz inequality give
$D_z=\avg{|\xiH|^2|\partial_z\xiH|^2}+2f_z
\geq3f_z$, with equality in two dimensions.
Integrating the resulting inequality over
$I=[s,s+\ell]$ and discarding the nonnegative terminal
fourth moment yield
\begin{equation}
 [f_z]_I\leq\frac{n+1}{12}\Ra^2M^2[e]_I
 +\frac{g(s)}{12\Pran\ell},\label{eq:favg}
\end{equation}
where $s$ is chosen such that $g(s)<\infty$ at finite
$\Pran$.
Taking the limit superior along the sequence of
intervals $I_j$ gives
\begin{equation}
 F_z:=\limsup_{j\to\infty}[f_z]_{I_j}
 \leq\frac{n+1}{12}\Ra^2M^2E.\label{eq:F}
\end{equation}
This fourth-moment constraint controls the wall-normal
variation of the squared vorticity magnitude, rather
than just that of the vorticity itself, providing
additional information beyond the conventional
quadratic balances.
As shown below, this additional information allows us
to obtain a stronger estimate of the near-wall vertical
velocity and thereby improve the heat-transport bound.

\textit{Weighted elliptic estimate.---}The vorticity constraints in Eqs.~\eqref{eq:E} and
\eqref{eq:F} relate the long-time averages of $e$ and
$f_z$ to the Nusselt number. To bound heat transport
using these constraints, we estimate the near-wall
vertical velocity in terms of $e$ and $f_z$ by
introducing the vertically weighted enstrophy
\begin{equation}
 W=\int_0^1\frac{q(r)}r\dd r,\quad
 q(r)=\overline{|\xiH|^2}(r).
\end{equation}
Here, $q(r)$ represents the horizontally averaged squared
vorticity magnitude at height $r$.
Unlike the ordinary enstrophy $e$, which weights the
squared vorticity magnitude uniformly throughout the
domain, $W$ assigns greater weight to vorticity near
the lower plate, where we will estimate the heat flux.

For a nonzero horizontal Fourier wavevector $\bm k$
with $a=|\bm k|$, Eq.~\eqref{eq:elliptic} and the
homogeneous Dirichlet boundary conditions for $w$ give
$\widehat w_{\bm k}(z)=-i\int_0^1G_a(z,r)
\bm k\cdot\widehat{\bm{\xi}}_{h,\bm k}(r)\dd r$,
where $G_a$ is the Dirichlet Green's function of
$-\partial_{zz}+a^2$,
\begin{equation}
 G_a(z,r)=\frac{\sinh(a\min\{z,r\})
 \sinh(a(1-\max\{z,r\}))}{a\sinh a}.
\end{equation}
Now we set $\mathcal K_a=aG_a$ as the weighted kernel function.
Using $|\bm k\cdot\widehat{\bm{\xi}}_{h,\bm k}|
\leq a|\widehat{\bm{\xi}}_{h,\bm k}|$ and applying
the weighted Cauchy--Schwarz inequality give
$|\widehat w_{\bm k}(z)|^2\leq\int_0^1r\mathcal K_a^2\dd r\times
\int_0^1|\widehat{\bm{\xi}}_{h,\bm k}(r)|^2/r\dd r$.
Since $a>0$ and $0\leq r\leq1$,
we have $\sinh(a(1-r))/\sinh a=e^{-ar}(1-e^{-2a(1-r)})/(1-e^{-2a})\leq e^{-ar}$.
Thus, $\mathcal K_a(z,r)\leq
\sinh(a\min\{z,r\})e^{-a\max\{z,r\}}$. Consequently, we can bound the weighted kernel as
\begin{align}
 \int_0^1r\mathcal K_a^2\dd r
 &\leq e^{-2az}\int_0^z r\sinh^2(ar)\dd r\nonumber\\
 &\quad+\sinh^2(az)\int_z^\infty re^{-2ar}\dd r
 \nonumber\\
 &=\frac{z}{4a}[1-(1+az)e^{-2az}].
\end{align}
Note that it is easy to show $1-(1+az)e^{-2az}\leq az$ for all $a,z\geq0$.
Therefore, $\int_0^1 r\mathcal K_a(z,r)^2\dd r
 \leq\frac{z^2}{4}$.
Since $\overline w=0$, summation over all nonzero
horizontal wavevectors and Parseval's identity yield
\begin{equation}
 \nrm{w(\cdot,z)}{2,h}^2
 \leq\frac{z^2}{4}W,\label{eq:velW}
\end{equation}
where $\nrm{w(\cdot,z)}{2,h}^2=\overline{|w|^2}(z)$
is the squared normalized horizontal $L^2$ norm.
The advantage of the weight $1/r$ is that the
corresponding kernel estimate is uniform in the
horizontal wavenumber and yields a velocity bound
linear in the distance from the lower plate.

Although the weight $1/r$ is singular at the lower
plate, the vanishing vorticity at the plate and the
control of the wall-normal variation of the squared
vorticity magnitude provided by $f_z$ allow us to
bound $W$ in terms of $e$ and $f_z$.
The boundary conditions imply $q(0)=q(1)=0$, while
by definition $q\geq0$ and $\int_0^1q\dd r=e$.
Differentiating $q$ gives
$q'=2\overline{\xiH\cdot\partial_r\xiH}$,
so $\int_0^1|q'|^2\dd r\leq4f_z$ by the
Cauchy--Schwarz inequality for the normalized
horizontal average.
For $0<h\leq1$, splitting the weighted enstrophy
integral at $r=h$, writing
$q(r)=\int_0^r q'(\eta)\dd\eta$, and interchanging
the order of integration yield
\begin{align}
 W&\leq\frac eh+\int_0^h q(r)(r^{-1}-h^{-1})\dd r
 \nonumber\\
 &=\frac eh+\int_0^h q'(r)
 [\log(h/r)-1+r/h]\dd r\nonumber\\
 &\leq\frac eh+2\sqrt{5hf_z/6},\label{eq:split}
\end{align}
where the last inequality follows from the
Cauchy--Schwarz inequality and
$\int_0^1(-\log t-1+t)^2\dd t=5/6$.
For $e>0$, the right-hand side is minimized at
$h=(6e^2/5f_z)^{1/3}$, which is admissible by the
vertical Poincar\'e inequality, since
$4f_z\geq\pi^2g\geq\pi^2e^2$.
For $e=0$, the weighted enstrophy vanishes and the
estimate is trivial. We thus obtain
\begin{equation}
 W\leq L(ef_z)^{1/3},\qquad
 L=3(5/6)^{1/3}.\label{eq:W}
\end{equation}
Combining Eqs.~\eqref{eq:velW} and \eqref{eq:W}
gives
$\nrm{w(\cdot,z)}{2,h}\leq
(\sqrt L/2)z(ef_z)^{1/6}$.
The weighted enstrophy thus provides a bridge between
the fourth-moment vorticity constraint and the near-wall
vertical velocity governing convective heat transport.
The fractional-power dependence of this velocity bound
on the enstrophy and quartic dissipation is central to
improving the heat-transport exponent.

\textit{Heat flux and optimization.---}The horizontally
averaged temperature equation gives
$\partial_t\overline T+
\partial_z(\overline{wT}-\partial_z\overline T)=0$.
Define the time-averaged total heat flux and Nusselt
number over $I=[s,s+\ell]$ as
$J_I(z)=[\overline{wT}-\partial_z\overline T]_I$
and $N_I=1+[\avg{wT}]_I$, respectively.
The total heat flux consists of a convective
contribution $\overline{wT}$ and a conductive
contribution $-\partial_z\overline T$.
Averaging the horizontally averaged temperature
equation over $I$ gives
$J_I'=(\overline T(z,s)-\overline T(z,s+\ell))/\ell$,
and hence $|J_I'|\leq2M/\ell$.
The fixed-temperature boundary conditions imply
$\int_0^1J_I(z)\dd z=N_I$, so
$|J_I(z)-N_I|\leq2M/\ell$ throughout the layer.
Thus, the height dependence of the time-averaged
total heat flux vanishes as $\ell\to\infty$, allowing
us to bound global heat transport by estimating the
heat flux near the lower plate.

Averaging $J_I$ over a layer of thickness
$0<\delta\leq1$ adjacent to the lower plate, and using
$T\geq-\epsilon$, $\overline w=0$, and
$|\vartheta|\leq M$, yield
\begin{equation}
 N_I\leq\frac{1+\epsilon}{\delta}
 +\frac M\delta\int_0^\delta
 [\nrm{w(\cdot,z)}{2,h}]_I\dd z
 +\frac{2M}{\ell}.\label{eq:heat}
\end{equation}
The first two terms on the right-hand side bound
the conductive and convective contributions,
respectively.
The latter is controlled by the near-wall vertical
velocity through the weighted elliptic estimate
established above.

Applying H\"older's inequality in time with exponents
$6$, $6$, and $3/2$ to the velocity estimate following
Eq.~\eqref{eq:W}, and integrating over $z$, give
\begin{equation}
 N_I\leq\frac{1+\epsilon}{\delta}
 +\frac{M\sqrt L}{4}\delta
 ([e]_I[f_z]_I)^{1/6}+\frac{2M}{\ell}.
\end{equation}
For fixed $\epsilon>0$ and the corresponding starting
time $s$, we take the limit superior along the sequence
of intervals $I_j$ and apply the two vorticity
constraints, Eqs.~\eqref{eq:E} and \eqref{eq:F}.
Finally, taking $\epsilon\downarrow0$ so that
$M\to1/2$, we obtain
\begin{equation}
 \Nu\leq\delta^{-1}
 +B_n\delta\Ra^{2/3}(\Nu-1)^{1/3},
 \label{eq:central}
\end{equation}
where $B_n=(\sqrt L/8)[(n+1)/48]^{1/6}$.
This inequality reveals the competing effects of the
conductive and convective contributions to the bound:
the former decreases with increasing $\delta$, whereas
the latter increases with $\delta$.
The fractional-power dependence of the convective
contribution on $\Nu-1$ arises from the fourth-moment
vorticity constraint and the weighted elliptic estimate.
For fixed $\Ra$ and $\Nu$, the right-hand
side of Eq.~\eqref{eq:central} is optimized at
$\delta_*=B_n^{-1/2}\Ra^{-1/3}\Nu^{-1/6}$.
As $\delta_*\leq1$ ($Ra\gg1$ and $\Nu>1$), substitution gives
$\Nu\leq2\sqrt{B_n}\Ra^{1/3}\Nu^{1/6}$,
and hence:
\begin{equation}
\Nu\leq C_n\Ra^{2/5}.
 \label{eq:final}
\end{equation}
Using $L=3(5/6)^{1/3}$, we obtain $C_n=C_2=(45/2048)^{1/10}$ for two-dimensional case  and $C_n=C_3=(15/512)^{1/10}$ for three-dimensional case.

\textit{Discussion.---}The new bound rules out all
asymptotic power laws $\Nu\sim c\Ra^\gamma$ with $c>0$
and $\gamma>2/5$ in the stated regimes.
The explicit prefactors exceed those of
Refs.~\cite{Whitehead2011,Whitehead2012}, so the
improvement is asymptotic: the bounds cross at
$\Ra\simeq2.4\times10^{22}$ (two dimensions) and
$1.9\times10^{23}$ (three dimensions, infinite $\Pran$).

Why does the fourth moment improve the exponent?
To illustrate the mechanism, we examine what can be
achieved using the quadratic enstrophy balance within
the same weighted framework.
Let $d=\avg{|\nabla\xiH|^2}$ denote the quadratic
enstrophy dissipation, which measures the spatial
variation of vorticity, and define
$D=\limsup_{j\to\infty}[d]_{I_j}$.
The quadratic enstrophy balance, with
$\theta=T-(1-z)$, gives
\begin{equation}
 [d]_I\leq\Ra[e]_I^{1/2}
 [\nrm{\nabla_h\theta}{2}^2]_I^{1/2}
 +\frac{e(s)}{2\Pran\ell}.
\end{equation}
The thermal energy balance
$\tfrac12(\nrm{\theta}{2}^2)'
+\nrm{\nabla\theta}{2}^2=\avg{wT}$
gives
$\lim_{j\to\infty}[\nrm{\nabla\theta}{2}^2]_{I_j}
=\Nu-1$,
and hence $D\leq\Ra^{3/2}(\Nu-1)$ by
Eq.~\eqref{eq:E}.
Unlike the fourth-moment constraint, this quadratic
constraint exploits the temperature gradient rather
than the pointwise temperature bound.

The vanishing vorticity at the lower plate gives
$q(r)\leq
r\int_0^r\overline{|\partial_z\xiH|^2}(\eta)\dd\eta
\leq rd$.
Splitting the weighted enstrophy integral at $r=h$,
as in the fourth-moment analysis, yields
$W\leq e/h+dh/2$.
Minimization at $h=(2e/d)^{1/2}\leq1$
(by vertical Poincar\'e for $e>0$) gives
$W\leq\sqrt{2}(ed)^{1/2}$.
Compared with the fourth-moment estimate
$W\leq L(ef_z)^{1/3}$, the quadratic estimate
involves a larger fractional exponent ($1/2$
rather than $1/3$).
Equation~\eqref{eq:velW} then gives
$\nrm{w(\cdot,z)}{2,h}\leq
2^{-3/4}z(ed)^{1/4}$.
Applying H\"older's inequality in time and using
the bounds on $E$ and $D$ in Eq.~\eqref{eq:heat}
therefore yield
\begin{equation}
 \Nu\leq\delta^{-1}
 +2^{-11/4}\delta\Ra^{5/8}(\Nu-1)^{1/2}.
 \label{eq:quadheat}
\end{equation}
In general, balancing the conductive and convective
contributions to a bound of the form
$\Nu\lesssim\delta^{-1}+\delta\Ra^\alpha\Nu^\beta$
for $\alpha>0$ and $0\leq\beta<2$ gives
$\Nu\lesssim\Ra^{\alpha/(2-\beta)}$ at large $\Ra$.
The fourth-moment constraint replaces
$(\alpha,\beta)=(5/8,1/2)$ by $(2/3,1/3)$,
as seen by comparing Eqs.~\eqref{eq:quadheat}
and \eqref{eq:central}.
Although the convective contribution to the bound
now depends more strongly on $\Ra$, its weaker
dependence on $\Nu$ more than compensates for this
increase, reducing the heat-transport exponent
from $5/12$ to $2/5$.
In three dimensions at finite $\Pran$, additional
vortex-stretching terms in the vorticity balances
are not controlled by this argument.

The result narrows the range of possible exponents
exceeding the classical steady-roll value $1/3$
to $(1/3,2/5]$.
A rigorous $\Nu=O(\Ra^{1/3})$ bound would strongly
support the optimality of the classical exponent
in light of the steady-roll evidence, although a
rigorous matching lower bound would be needed to
establish optimality.
Within the present framework, a possible route
toward the $1/3$ exponent is to establish
$\limsup_{j\to\infty}[W]_{I_j}\lesssim E$, uniformly in $\Ra$,
$\epsilon$, the horizontal periods, and, in two
dimensions, $\Pran$.
Such a constraint would imply that the enhanced
weighting of near-wall vorticity does not introduce
additional $\Ra$ dependence into the long-time
enstrophy estimate.
Indeed, Eq.~\eqref{eq:velW} gives
$[\nrm{w(\cdot,z)}{2,h}]_I\leq(z/2)[W]_I^{1/2}$,
and Eq.~\eqref{eq:heat} would then give
$\Nu\lesssim\delta^{-1}
+\delta\Ra^{1/2}(\Nu-1)^{1/2}$,
implying $\Nu=O(\Ra^{1/3})$.
The singular weight $1/r$ may, however, introduce
logarithmic growth for steady rolls with nearly
homogenized vorticity and thinning boundary
layers~\cite{ChiniCox2009,Wen2020JFM}.
Even a weaker constraint
$\limsup_{j\to\infty}[W]_{I_j}\lesssim E\log\Ra$
at large $\Ra$ would imply
$\Nu=O(\Ra^{1/3}(\log\Ra)^{1/3})$,
excluding all power laws with exponents greater
than $1/3$.
Neither proposed constraint is established here.
A sharper direct estimate of the near-wall vertical
velocity could also bypass the potential logarithmic
obstruction.

Broadly speaking, the present result demonstrates that
higher-order dynamical constraints can improve (lower)
rigorous transport bounds even when conventional
quadratic balances have been extensively exploited.

\paragraph*{Data availability.} No data were generated or analyzed in this theoretical study.
\paragraph*{Conflicts of interest.} The authors declare no conflicts of interest.
\paragraph*{AI Use Disclosure.} ChatGPT (OpenAI) was used to find the higher vorticity constraint and assist language editing. Z. Ding and B. Wen directed its use, independently verified the mathematical derivations and take full responsibility for the final manuscript.

\bibliography{myrefs}

\end{document}